\documentclass[letterpaper,journal]{IEEEtran}
\usepackage[T1]{fontenc}
\usepackage[utf8]{inputenc}
\usepackage{amsmath,amsfonts}
\usepackage{graphicx}
\usepackage{array,multirow}
\usepackage{textcomp}
\usepackage{stfloats}
\usepackage{url}
\usepackage{cite}
\usepackage[hidelinks]{hyperref}
\usepackage{orcidlink}
\begin{document}
\flushbottom % Align the bottoms of the two columns.
\title{DaYu-3DCloudRet: Retrieval of 3D Cloud Properties From Dual-Geostationary Satellite Observations Using a Conditional Diffusion Model}
\author{Haixia Xiao\,\orcidlink{0000-0001-8680-9086} and Feng Zhang\,\orcidlink{0000-0003-4373-4058}%
\thanks{This work was supported by the Shanghai Typhoon Research Foundation under Grant TFJJ202604.
(Corresponding author: Feng Zhang; e-mail: fengzhang@fudan.edu.cn.)}%
\thanks{Haixia Xiao and Feng Zhang are with the Key Laboratory of Polar Atmosphere-Ocean-Ice System for Weather and Climate of Ministry of Education/Shanghai Key Laboratory of Ocean-Land-Atmosphere Boundary Dynamics and Climate Change, Department of Atmospheric and Oceanic Sciences \& Institutes of Atmospheric Sciences, Fudan University, Shanghai, 200438, China.}%
\thanks{Haixia Xiao is also with the Shanghai Typhoon Institute, China Meteorological Administration, Shanghai 200030, China, and the Nanjing Innovation Institute for Atmospheric Sciences, Chinese Academy of Meteorological Sciences-Jiangsu Meteorological Service, Nanjing 210041, China (e-mail: haixiaxiao3@gmail.com).}%
}

\maketitle
\begin{abstract}
3D cloud properties underpin efforts to characterize cloud--radiation interactions and understand weather systems. Active satellite sensors provide cloud vertical structure but have limited coverage, whereas passive geostationary sensors offer broader coverage but limited profiling capability. Obtaining spatiotemporally continuous 3D cloud properties therefore remains challenging. Here, we develop a conditional diffusion model (DaYu-3DCloudRet) for retrieving 3D cloud properties using dual-geostationary observations from the Advanced Geostationary Radiation Imager (AGRI) aboard Fengyun-4B (FY-4B) and the Advanced Himawari Imager (AHI) aboard Himawari-8/9, together with ERA5 reanalysis fields. Trained using the EarthCARE cloud product as a reference, the model learns the relationship between multi-angle radiances and cloud vertical structure. It retrieves cloud phase (CLP) and cloud effective radius (CER) from 0 to 16 km altitude at horizontal and vertical grid spacings of 4 km and 200 m, respectively. Evaluation against independent EarthCARE profiles shows that DaYu-3DCloudRet achieves an overall CLP classification accuracy of 87.35\% and an F1-score of 0.78, with a CER mean absolute error of 23.06 \ensuremath{\mu}m. The corresponding mean absolute errors for cloud-top and cloud-base heights are 1.12 and 1.32 km, respectively. Ablation experiments demonstrate that combining observations from both geostationary satellites improves cloud-height estimates over single-satellite configurations. Permutation feature importance analysis reveals that shortwave-infrared channels dominate CER retrieval, with substantial contributions from visible and thermal-infrared channels, while visible, shortwave-infrared, water-vapor, and thermal-infrared channels jointly contribute to CLP classification. This capability to map 3D cloud properties provides a data source for studying cloud--radiation interactions and monitoring the evolution of weather systems.
\end{abstract}


\section{Introduction}\label{sec:introduction}

\IEEEPARstart{C}{louds} cover approximately two-thirds of Earth's surface and play a central role in regulating the energy budget of the Earth--atmosphere system~\cite{forman2010,fu2020}. Their pronounced horizontal heterogeneity and complex vertical structures make them difficult to represent accurately in numerical models. Consequently, uncertainties in cloud processes and feedbacks remain a major source of uncertainty in estimates of climate sensitivity and future climate projections~\cite{bony2015}. In particular, the vertical arrangement of liquid and ice clouds and variations in cloud effective radius (CER) influence cloud optical properties, radiative transfer, and atmospheric heating rates~\cite{liou2002,wang1998}. Such vertical heterogeneity is especially pronounced in multilayer and convective cloud systems, where cloud-top or column-averaged properties alone cannot fully characterize the underlying cloud structure. Therefore, spatially comprehensive and temporally continuous information on 3D cloud properties is essential for accurately quantifying cloud radiative effects and improving numerical weather prediction and climate simulations~\cite{barker2008,yan2024}.

Cloud properties are commonly obtained from aircraft observations, ground-based remote sensing instruments, and satellite sensors. Aircraft measurements provide relatively accurate information on cloud properties, but their spatial and temporal coverage is limited and their operational costs are high. Ground-based cloud radars and lidars offer continuous observations of cloud vertical structure at high temporal resolution, although their spatial representativeness is restricted by the geographic distribution of observing sites~\cite{protat2009,zhong2009,zhou2021}. Spaceborne active sensors, such as the cloud-profiling radar aboard CloudSat and the lidar aboard Cloud-Aerosol Lidar and Infrared Pathfinder Satellite Observation (CALIPSO), extend these observations to broader geographic regions and provide vertically resolved information on cloud structure and microphysical properties~\cite{protat2010,oreopoulos2017,bertrand2024}. More recently, the Earth Cloud, Aerosol and Radiation Explorer (EarthCARE) mission has advanced cloud profiling capabilities by combining complementary radar, lidar, and passive measurements, enabling a more comprehensive characterization of cloud vertical structure~\cite{wehr2023,eisinger2024,mason2024}. Nevertheless, spaceborne active sensors primarily sample clouds along narrow ground tracks, and the revisit frequency of polar-orbiting satellites is insufficient to continuously capture the rapid evolution of cloud systems over extensive regions.

Geostationary satellite imagers, such as the Advanced Geostationary Radiation Imager (AGRI) aboard Fengyun-4B (FY-4B) and the Advanced Himawari Imager (AHI) aboard Himawari-8/9, offer broad spatial coverage, high temporal resolution, and continuous observations, making them well suited for persistent monitoring of cloud development and evolution. Conventional cloud retrieval methods have employed radiative-transfer-based look-up tables~\cite{min2017,letu2020}, optimal estimation techniques~\cite{iwabuchi2018}, and split-window approaches~\cite{inoue2002} to derive cloud properties from visible and infrared observations. More recently, deep learning techniques have demonstrated considerable potential for retrieving cloud-top height (CTH), CER, and other cloud properties by capturing nonlinear relationships between satellite radiances and cloud characteristics~\cite{wang2022,xiao2025,li2026}. In addition, dual-satellite stereoscopic observations (FY-4A and FY-4B) have been used to retrieve CTH by exploiting differences in viewing geometry~\cite{huang2024}. Despite these advances, conventional geostationary cloud products primarily describe cloud-top characteristics or column-scale properties, providing limited information on the vertical distributions of cloud microphysical properties. This limitation is particularly important for vertically heterogeneous and multilayer cloud systems, where cloud-top observations alone cannot adequately represent the properties of underlying cloud layers.

Recent advances in artificial intelligence have enabled the reconstruction of cloud vertical structure by combining passive satellite observations with vertically resolved measurements from active sensors. Leinonen et al.~\cite{leinonen2019} demonstrated the feasibility of generating CloudSat-like radar reflectivity profiles from Moderate Resolution Imaging Spectroradiometer (MODIS) observations using a conditional generative adversarial network. In addition, Brüning et al.~\cite{bruning2024} combined CloudSat radar reflectivity profiles with geostationary satellite observations to reconstruct 3D radar reflectivity fields using an artificial intelligence approach. Lin et al.~\cite{lin2025} integrated observations from the FY-4A AGRI, ERA5 reanalysis data, and vertical constraints from the Cloud-Aerosol Lidar with Orthogonal Polarization (CALIOP) aboard CALIPSO to develop a neural-network-based cloud fraction retrieval model, enabling 3D cloud fraction estimation across the geostationary satellite domain. More recently, Jeggle et al.~\cite{jeggle2025} introduced IceCloudNet, which retrieves vertically resolved ice water content and ice crystal number concentration from Spinning Enhanced Visible and Infrared Imager (SEVIRI) observations using radar--lidar retrievals as reference data. These studies demonstrate the potential of integrating passive satellite measurements with active-sensor observations to reconstruct cloud vertical structure over extensive regions. However, existing approaches have primarily focused on cloud occurrence, radar reflectivity, or selected ice-cloud microphysical properties. Moreover, most existing approaches rely on a single viewing geometry and are therefore affected by parallax-induced cloud-position errors~\cite{huang2024}.

To address these limitations, this study develops DaYu-3DCloudRet, a conditional diffusion model for retrieving spatiotemporally continuous 3D distributions of cloud phase (CLP) and CER from dual-geostationary satellite observations. The model combines the complementary advantages of stereoscopic observations from FY-4B AGRI and Himawari-8/9 AHI with atmospheric background fields from ERA5. Vertical cloud products from the EarthCARE Cloud Profiling Radar are used as reference data to train DaYu-3DCloudRet to learn the conditional relationship between multisource observations and cloud microphysical profiles. Retrieval performance is quantitatively evaluated against independent EarthCARE profiles, with particular emphasis on CLP classification, CER estimation, and cloud-height characterization. Ablation experiments are conducted to assess the contributions of the two geostationary satellites and the atmospheric background information, while permutation feature importance analysis is used to investigate the roles of individual spectral channels and meteorological variables. Overall, DaYu-3DCloudRet provides a framework for extending vertical cloud information from spaceborne active sensors to the broader spatial coverage and higher observation frequency of geostationary satellites, offering new opportunities for characterizing the 3D structure and evolution of cloud properties.

\section{Data and methods}\label{sec:data-methods}

\subsection{Data}\label{sec:data}

\subsubsection{EarthCARE cloud products}\label{sec:earthcare}

EarthCARE is a joint Earth observation mission of the European Space Agency and the Japan Aerospace Exploration Agency (JAXA). The satellite carries four instruments: the Cloud Profiling Radar (CPR), the Atmospheric Lidar, the Multi-Spectral Imager, and the Broadband Radiometer. Together, these instruments provide vertically resolved observations of clouds and aerosols, as well as multispectral and broadband radiances, supporting investigations of cloud--aerosol--radiation interactions. The CPR is a nadir-pointing Doppler radar operating at 94 GHz (W band) that provides vertical profiles of radar reflectivity factor and Doppler velocity associated with cloud and precipitation particles. The upper limit of its observation window is set to 16, 18, or 20 km depending on latitude. The radar has a vertical resolution of 500 m and a vertical sampling interval of 100 m. Its nominal surface footprint is approximately 750 m in diameter, and the measurements are integrated over approximately 500 m along track~\cite{wehr2023}. The JAXA CPR cloud products used in this study are provided on the Joint Standard Grid, with nominal grid spacings of 1 km along track and 100 m vertically~\cite{eisinger2024,sato2025}.

In this study, the JAXA Level-2a CPR cloud product (CPR\_CLP\_2A) is used as the reference dataset for 3D cloud properties retrieval. The product provides cloud mask, CLP, cloud particle type, and CER, which together characterize the along-track vertical structure and microphysical properties of clouds~\cite{sato2025}. CLP is grouped into three classes: clear sky, liquid cloud, and ice cloud. The cloud particle type variable distinguishes cloud particles from precipitating hydrometeors, including drizzle, rain, and snow.

\subsubsection{Geostationary satellite observations}\label{sec:geostationary}

\begin{figure*}[!tb]
\centering
\includegraphics[width=1\textwidth]{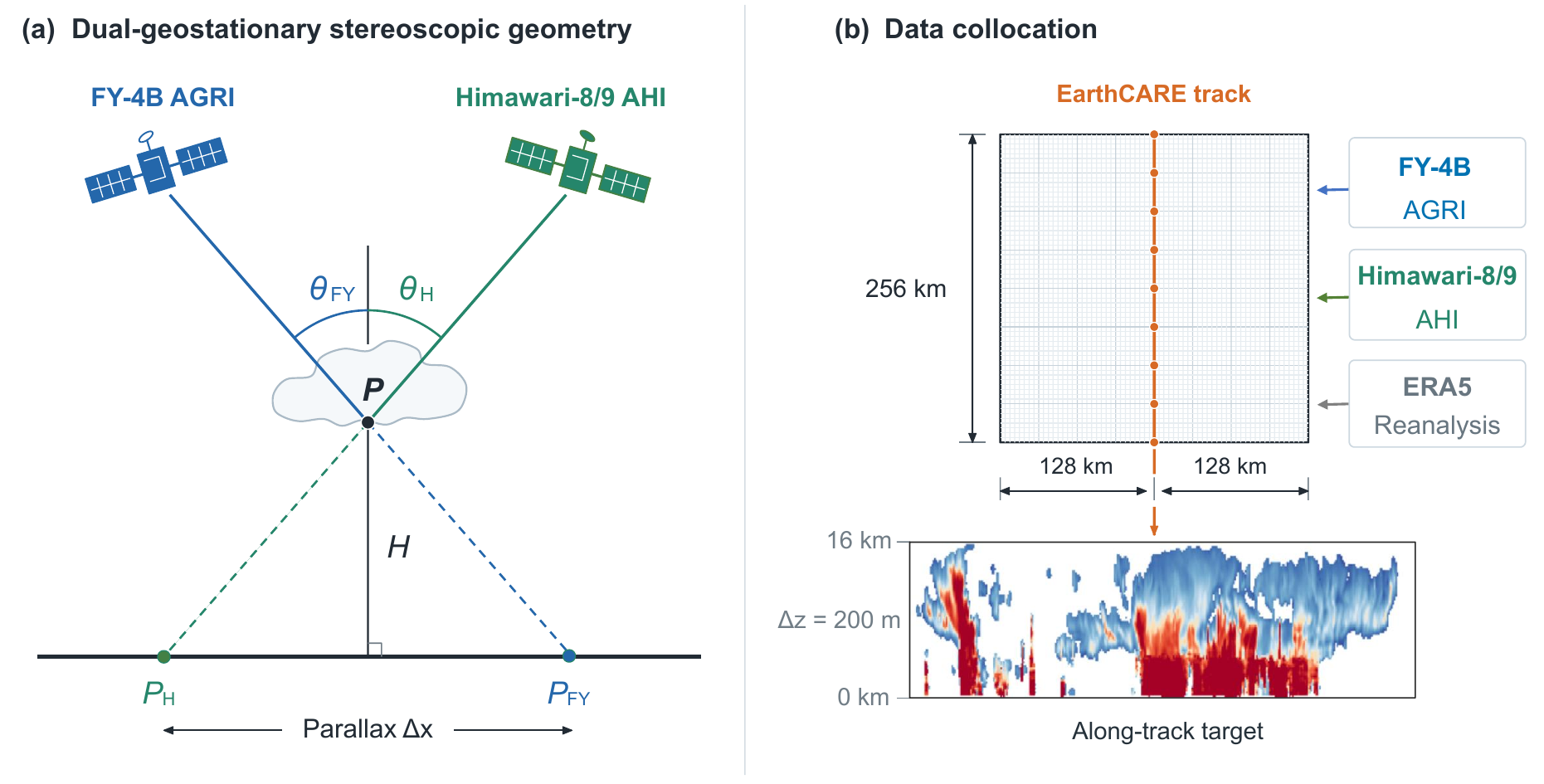}
\caption{Dual-geostationary viewing geometry and multisource data collocation. (a) Schematic of cloud parallax observed by FY-4B AGRI and Himawari-8/9 AHI, illustrating the relationship between cloud height (H), viewing zenith angles (\(\theta_{\mathrm{FY}}\) and \(\theta_{\mathrm{H}}\)), and parallax displacement (\(\Delta x\)). Under a local planar approximation with opposing viewing directions, the parallax is given by \(\Delta x \approx H(\tan\theta_{\mathrm{FY}}+\tan\theta_{\mathrm{H}})\). (b) Spatiotemporal collocation of AGRI, AHI, and ERA5 data onto a 64 \ensuremath{\times} 64 horizontal grid centered on the EarthCARE CPR ground track, with the corresponding EarthCARE vertical profiles serving as reference data.}
\label{fig:1}
\end{figure*}

Geostationary satellites positioned at different longitudes can observe the same cloud systems from different viewing directions within their overlapping coverage. When off-nadir observations are geolocated with respect to a reference surface, elevated cloud features appear horizontally displaced from their true positions because of parallax (Fig.~\ref{fig:1}(a)). For example, consider a cloud top 15 km above the reference surface at 0\ensuremath{^{\circ}} latitude and 122.85\ensuremath{^{\circ}}E longitude, midway between the nominal sub-satellite longitudes of FY-4B (105\ensuremath{^{\circ}}E) and Himawari-8/9 (140.7\ensuremath{^{\circ}}E). The satellite viewing zenith angle (VZA) at the cloud top is approximately 20.96\ensuremath{^{\circ}} for each satellite, yielding a horizontal parallax displacement of approximately 5.75 km for each satellite under a local tangent-plane approximation. In this equatorial configuration, the apparent cloud positions are displaced in opposite east--west directions. These view-dependent displacements provide geometric information that can help constrain cloud horizontal position and height~\cite{huang2024}. Accordingly, this study combines observations from FY-4B AGRI and Himawari-8/9 AHI as conditional inputs to retrieve the vertical distributions of CLP and CER.

\begin{table*}[!tb]
\caption{Data sources, variables, and their spatiotemporal resolutions used in this study.}
\label{tab:1}
\centering
\footnotesize
\renewcommand{\arraystretch}{1.2}
\begin{tabular}{@{}p{0.19\textwidth}p{0.46\textwidth}p{0.13\textwidth}p{0.13\textwidth}@{}}
\hline
\textbf{Data} & \textbf{Variables} & \shortstack[l]{\textbf{Temporal}\\\textbf{Resolution}} & \shortstack[l]{\textbf{Spatial}\\\textbf{Resolution}} \\
\hline
EarthCARE CPR\_CLP\_2A & CLP; CER; cloud particle type & --- & 1 km \ensuremath{\times} 100 m \\
FY-4B AGRI & 15 spectral channels: 0.47, 0.65, 0.825, 1.379, 1.61, 2.25, 3.75H, 3.75L, 6.25, 6.95, 7.42, 8.55, 10.80, 12.00, and 13.30 \ensuremath{\mu}m; VZA & 15 min & 4 km \\
Himawari-8/9 AHI & 16 spectral channels: 0.47, 0.51, 0.64, 0.86, 1.6, 2.3, 3.9, 6.2, 6.9, 7.3, 8.6, 9.6, 10.4, 11.2, 12.4, and 13.3 \ensuremath{\mu}m; VZA & 10 min & 5 km \\
ERA5 & T and RH at 27 pressure levels (1000--100 hPa) & 1 h & 0.25\ensuremath{^{\circ}} \ensuremath{\times} 0.25\ensuremath{^{\circ}} \\
\hline
\end{tabular}
\end{table*}

FY-4B is the second satellite in China's second-generation Fengyun-4 geostationary meteorological satellite series. Launched in June 2021, FY-4B has provided operational observations from its nominal orbital position at 105\ensuremath{^{\circ}}E since 5 March 2024, covering East Asia, South Asia, and the western Pacific. The satellite carries the AGRI, which has 15 spectral channels spanning the visible to thermal-infrared regions, with central wavelengths ranging from 0.47 to 13.30 \ensuremath{\mu}m (Table~\ref{tab:1}). AGRI provides full-disk observations at 15-min intervals, with channel-dependent spatial resolutions ranging from 0.5 to 4 km at the sub-satellite point. All 15 AGRI spectral channels and the VZA (Table~\ref{tab:1}) are used as model inputs in this study.

Himawari-8 and Himawari-9 are geostationary meteorological satellites operated by the Japan Meteorological Agency, with a nominal sub-satellite longitude of 140.7\ensuremath{^{\circ}}E. Both satellites carry the AHI, which provides observations in 16 spectral channels spanning the visible, near-infrared, shortwave-infrared, and thermal-infrared regions, with central wavelengths ranging from approximately 0.47 to 13.3 \ensuremath{\mu}m. The nominal spatial resolution varies from 0.5 to 2 km depending on the spectral channel, while full-disk observations are acquired at 10-min intervals~\cite{bessho2016}. These multispectral observations enable frequent monitoring of cloud distributions and atmospheric conditions over East Asia and the western Pacific. All 16 AHI spectral channels and the VZA are used as model inputs, with the channel specifications summarized in Table~\ref{tab:1}.

\subsubsection{ERA5 reanalysis data}\label{sec:era5}

Hourly ERA5 pressure-level reanalysis data from the European Centre for Medium-Range Weather Forecasts are used to provide the thermodynamic and moisture background fields for the retrieval model. ERA5 provides global hourly reanalysis fields on a 0.25\ensuremath{^{\circ}} \ensuremath{\times} 0.25\ensuremath{^{\circ}} grid and includes 37 pressure levels ranging from 1000 to 1 hPa~\cite{hersbach2020}. Because clouds in the study region occur primarily within the troposphere~\cite{lin2025}, temperature (T) and relative humidity (RH) profiles at 27 pressure levels from 1000 to 100 hPa are selected. The temperature profiles describe the atmospheric thermodynamic structure associated with ice--water phase transitions and cloud-top thermal conditions, whereas the relative humidity profiles characterize moisture availability.

\subsection{Data processing}\label{sec:processing}

To ensure spatial consistency among the datasets, the EarthCARE cloud profiles were resampled to a horizontal spacing of 4 km and a vertical spacing of 200 m, covering an altitude range of approximately 0--16 km. The 4-km horizontal grid was adopted as the common analysis grid for the multisource observations. Data acquired from September 2024 to December 2025 were used to construct the collocated dataset, with the EarthCARE CPR ground track serving as the spatial and temporal reference.

For each sample, 64 reference profiles were generated by resampling consecutive EarthCARE profiles along an approximately 256-km segment of the CPR ground track. A 64 \ensuremath{\times} 64-pixel input window (256 km \ensuremath{\times} 256 km at 4-km grid spacing) was centered on the track, extending approximately 128 km to either side (Fig.~\ref{fig:1}(b)). The surrounding geostationary satellite observations and ERA5 fields provide spatial context for retrieving the along-track vertical distributions of CLP and CER.

Temporal collocation was performed using the EarthCARE acquisition time as the reference. The nearest FY-4B AGRI and Himawari-8/9 AHI observations were selected within \ensuremath{\pm}10 and \ensuremath{\pm}5 min, respectively, while the nearest hourly ERA5 fields were used with a maximum time difference of 30 min. For spatial collocation, FY-4B AGRI observations were extracted over the 64 \ensuremath{\times} 64-pixel domain, whereas Himawari-8/9 AHI observations and ERA5 temperature and relative humidity fields were interpolated onto the common 4-km grid using bilinear interpolation. All input variables were subsequently scaled using min--max normalization.

After multisource collocation, removal of samples with missing values, and quality control of the reference labels, 29,448 valid samples were retained. All samples acquired in 2024 were included in the training set. For each month in 2025, samples acquired on days 11, 12, 21, 22, and 23 were assigned to the test set, while those acquired on days 13, 14, and 15 were assigned to the validation set. Samples from the remaining days were used for training. Considering the 25-day revisit cycle of EarthCARE, this date-based partitioning reduces overlap among the orbital tracks represented in the training, validation, and test sets. The resulting training, validation, and test sets contained 22,846, 2,739, and 3,863 samples, respectively.

\subsection{Conditional diffusion model}\label{sec:diffusion}

\begin{figure*}[!tb]
\centering
\includegraphics[width=0.78\textwidth]{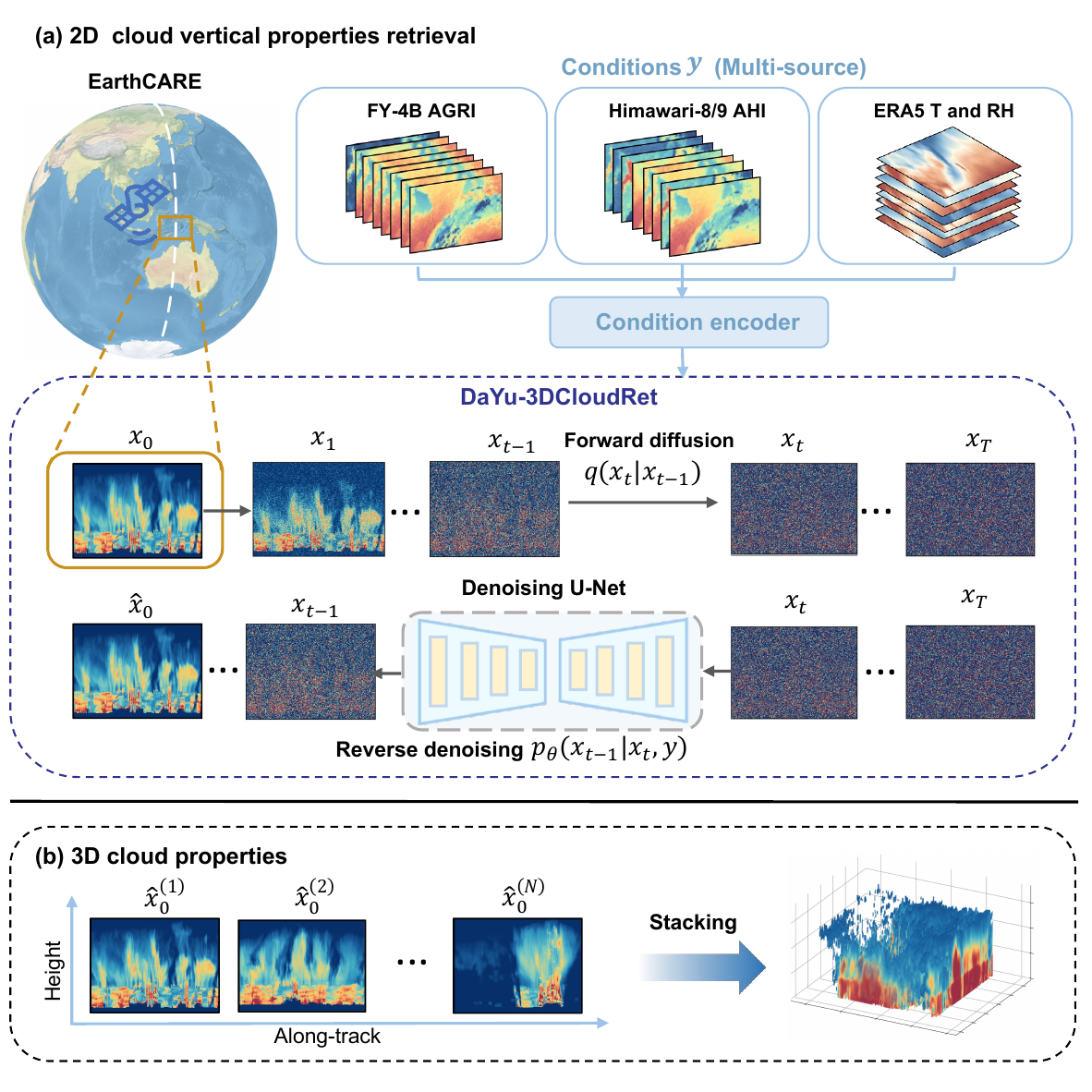}
\caption{Framework of DaYu-3DCloudRet for 3D cloud-property retrieval. \(y\) denotes the conditional input, comprising the FY-4B AGRI and Himawari-8/9 AHI multispectral channels, the VZAs of both satellites, and the ERA5 temperature and relative humidity profiles; \(x_0\) denotes the target cloud properties, while \(\hat{x}_0\) denotes the corresponding retrievals.}
\label{fig:2}
\end{figure*}

DaYu-3DCloudRet is a conditional diffusion model developed to retrieve the vertical distributions of CLP and CER from multisource satellite observations and ERA5 atmospheric fields (Fig.~\ref{fig:2}). Let \(y\) denote the conditional inputs, comprising the FY-4B AGRI and Himawari-8/9 AHI multispectral channels, the VZAs of both satellites, and the ERA5 temperature and relative humidity profiles. Let \(x_0\) denote the clean target representation of the cloud properties. The model learns a conditional distribution \(p_{\theta}(x_0\mid y)\), where \(\theta\) represents the trainable model parameters.

The forward diffusion process progressively perturbs \(x_0\) with Gaussian noise over \(T\) steps according to a predefined variance schedule \(\{\beta_t\}_{t=1}^{T}\), with \(0<\beta_t<1\)~\cite{song2021}. The forward transition is given by \(q(x_t\mid x_{t-1})=\mathcal{N}(\sqrt{\alpha_t}\,x_{t-1},\beta_t I)\), where \(\alpha_t=1-\beta_t\). By defining \(\bar{\alpha}_t=\prod_{i=1}^{t}\alpha_i\), the noisy state \(x_t\) at an arbitrary diffusion step \(t\) can be expressed directly in terms of \(x_0\) as

\begin{equation}
\begin{aligned}
x_t &= \sqrt{\bar{\alpha}_t}\,x_0+\sqrt{1-\bar{\alpha}_t}\,\epsilon, \\
\epsilon &\sim \mathcal{N}(\mathbf{0},I),
\end{aligned}
\label{eq:1}
\end{equation}

where \(\epsilon\) is standard Gaussian noise with the same shape as \(x_0\), \(\mathbf{0}\) is the zero vector, and \(I\) is the identity matrix in the vectorized target space. When \(\bar{\alpha}_T\) is sufficiently small, the distribution of the terminal state approaches \(\mathcal{N}(\mathbf{0},I)\). In the reverse diffusion process, the model starts from \(x_T\sim\mathcal{N}(\mathbf{0},I)\) and progressively reconstructs the target cloud properties conditioned on the multisource observations \(y\). At each diffusion step \(t\), a neural network \(\epsilon_{\theta}(x_t,t,y)\) estimates the noise \(\epsilon\) in \eqref{eq:1}. The predicted noise is used to parameterize the mean \(\mu_{\theta}(x_t,t,y)\) of the Gaussian reverse transition \(p_{\theta}(x_{t-1}\mid x_t,y)\), whose covariance is fixed to \(\beta_t I\) rather than learned. The network is trained by minimizing the following masked noise-prediction loss:

\begin{equation}
L_{\mathrm{diff}}=\mathbb{E}_{(x_0,y),t,\epsilon}\!\left[\left\|M\odot\left(\epsilon-\epsilon_{\theta}(x_t,t,y)\right)\right\|_2^2\right],
\label{eq:2}
\end{equation}

where \(M\) is a binary validity mask, with entries equal to one for valid target elements and zero for missing or physically meaningless elements. The operator \(\odot\) denotes element-wise (Hadamard) multiplication, and \(\|\cdot\|_2\) denotes the Euclidean norm of the vectorized masked error field. The squared norm therefore sums the squared noise-prediction errors over valid target elements. The expectation is taken over training pairs \((x_0,y)\), diffusion steps \(t\), and standard Gaussian noise realizations \(\epsilon\).

The noise-prediction network \(\epsilon_{\theta}\) comprises a conditional encoder and a U-Net backbone. The encoder is a four-level convolutional network that maps the 87 conditional channels of \(y\), stacked on a 64 \ensuremath{\times} 64 horizontal grid, onto shallow features that retain the spatial detail of the radiance fields and deep features whose receptive field covers the full conditional domain. The U-Net operates on the 64 \ensuremath{\times} 80 target grid of 64 along-track positions and 80 vertical levels, with four resolution levels of 128, 256, 512, and 512 channels. Each level contains two residual blocks with group normalization and SiLU activation~\cite{elfwing2018}; self-attention is applied at the two coarsest levels, skip connections link matching resolutions, and the diffusion step \(t\) enters each residual block as a sinusoidal embedding. The encoder features condition the U-Net through per-pixel affine modulation of the input at the finest resolution and through cross-attention in the middle block. The network returns a noise estimate on the same grid, with no auxiliary regression head. Subsequently, the trained DaYu-3DCloudRet is applied to spatially distributed transects, and the resulting 2D along-track-height fields are assembled according to their geographic coordinates to construct 3D cloud property fields.

\subsection{Model evaluation}\label{sec:evaluation}

The CLP classification and CER retrieval performance of DaYu-3DCloudRet is evaluated using metrics commonly employed in cloud retrieval studies. For the CLP classification, the overall accuracy (OA) and the F1-score are used~\cite{ji2026}. For the retrieved CER, CTH, and cloud-base height (CBH), the mean bias error (MBE), mean absolute error (MAE), and the root mean square error (RMSE) are used~\cite{wu2026}:

\begin{equation}
\mathrm{MBE}=\frac{1}{N}\sum_{n=1}^{N}(\hat{x}_n-x_n),
\label{eq:3}
\end{equation}

\begin{equation}
\mathrm{MAE}=\frac{1}{N}\sum_{n=1}^{N}|\hat{x}_n-x_n|,
\label{eq:4}
\end{equation}

\begin{equation}
\mathrm{RMSE}=\sqrt{\frac{1}{N}\sum_{n=1}^{N}(\hat{x}_n-x_n)^2},
\label{eq:5}
\end{equation}

where \(\hat{x}_n\) and \(x_n\) denote the retrieved value and the corresponding EarthCARE reference value for the \emph{n}th valid retrieval--reference pair, respectively, and \emph{N} is the total number of valid pairs for the metric being evaluated. CTH and CBH are determined from each retrieved or reference CLP profile as the altitudes of the highest and lowest grid cells classified as cloudy, respectively. For CER evaluation, only grid cells identified as cloud particles are retained; those classified as precipitating hydrometeors are excluded.

To assess the contributions of individual data sources and spectral groups, five ablation configurations were compared with the full-input DaYu-3DCloudRet (AGRI + AHI + ERA5). Three configurations excluded one data source at a time: without FY-4B AGRI (w/o AGRI), without Himawari-8/9 AHI (w/o AHI), or without ERA5 (w/o ERA5). The other two configurations used both satellite imagers and ERA5 but were restricted to the visible, near-infrared, and shortwave-infrared channels (VIS + ERA5) or the thermal-infrared channels (IR + ERA5). All six configurations used the same training, validation, and test sets, model backbone, training procedure, and evaluation metrics; only the conditional input variables differed.

\section{Results}\label{sec:results}

\subsection{Model accuracy assessment}\label{sec:accuracy}

\begin{figure*}[!tb]
\centering
\includegraphics[width=1\textwidth]{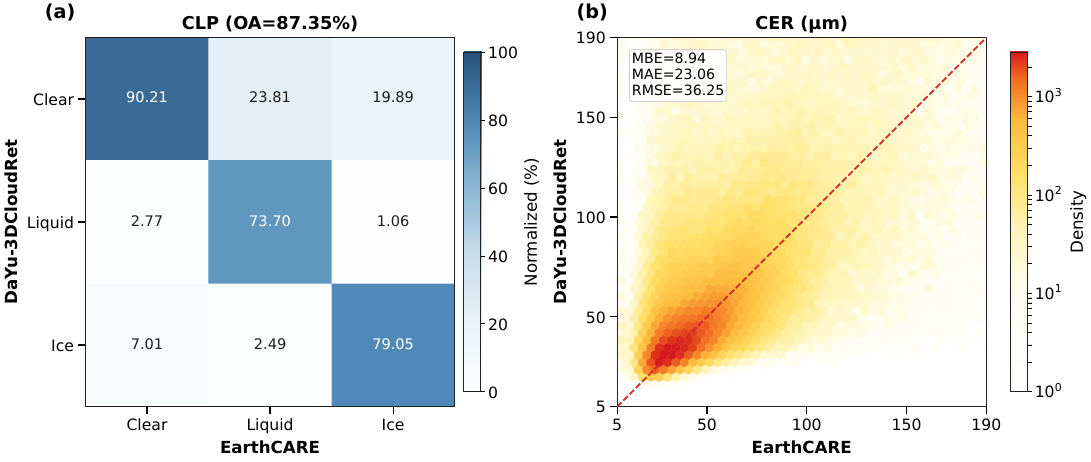}
\caption{Overall retrieval accuracy of DaYu-3DCloudRet. (a) Confusion matrix of CLP classification. (b) Scatter density plot of DaYu-3DCloudRet versus EarthCARE CER; the red dashed line denotes the 1:1 line.}
\label{fig:3}
\end{figure*}

To assess the overall capability of DaYu-3DCloudRet in retrieving CLP and CER, its retrievals over the test set were compared against the EarthCARE reference. Fig.~\ref{fig:3} shows the confusion matrix of CLP classification and the scatter density distribution of DaYu-3DCloudRet versus EarthCARE CER. For CLP, the model achieves an OA of 87.35\% and is most reliable over clear-sky regions, with an accuracy of 90.21\%. Among cloudy samples, ice and liquid clouds are identified with accuracies of 79.05\% and 73.70\%, respectively, while 23.81\% of liquid clouds are misclassified as clear sky (Fig.~\ref{fig:3}(a)). This occurs because ice clouds generally reside in the upper part of the cloud column whereas liquid clouds lie mainly in the lower part; the limited penetration of passive observations hinders the detection of low-level liquid clouds relative to ice clouds. For CER, the retrievals are distributed around the 1:1 reference line, with an MAE and RMSE of 23.06 and 36.25 \ensuremath{\mu}m, respectively. The retrievals agree well over the dominant 20--60 \ensuremath{\mu}m range, although an overall overestimation is evident (MBE of 8.94 \ensuremath{\mu}m; Fig.~\ref{fig:3}(b)). Overall, despite these errors, DaYu-3DCloudRet identifies CLP and retrieves CER reasonably well, providing effective constraints on 3D cloud structure.

\begin{figure*}[!tb]
\centering
\includegraphics[width=0.82\textwidth]{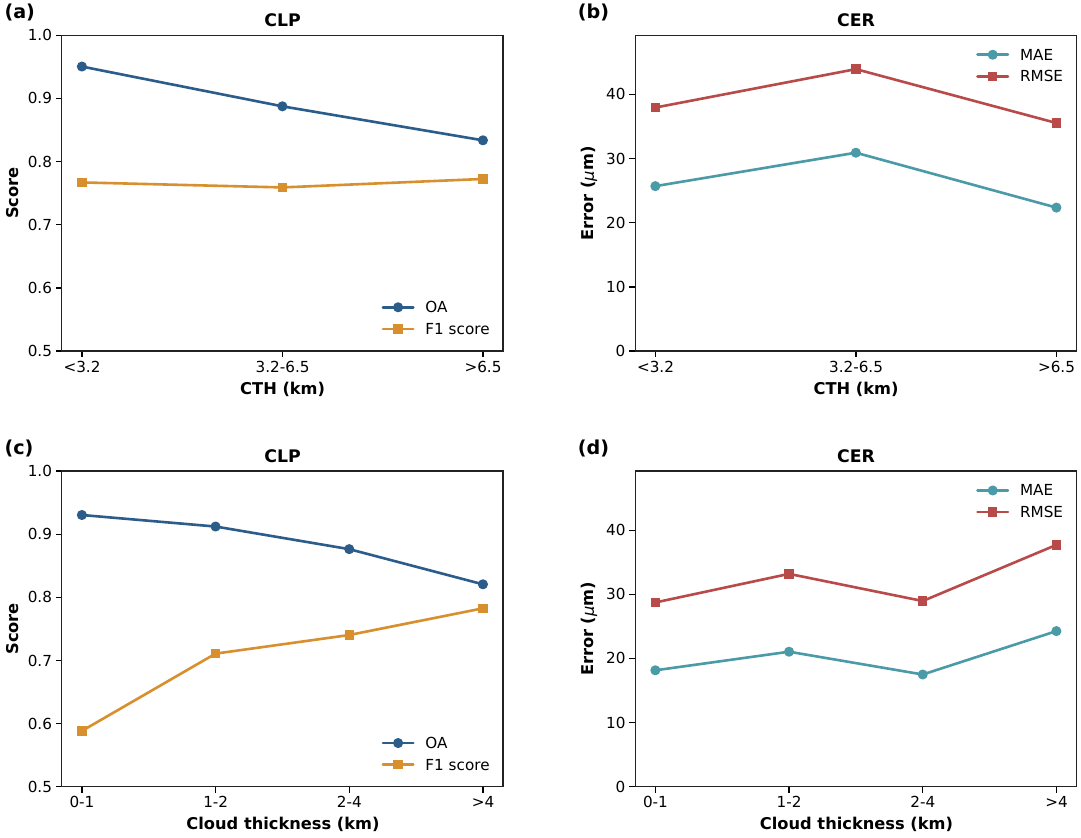}
\caption{Retrieval accuracy of DaYu-3DCloudRet across different (a, b) CTH and (c, d) cloud thickness intervals, showing (a, c) OA and F1-score for CLP and (b, d) MAE and RMSE for CER.}
\label{fig:4}
\end{figure*}

To further examine the robustness of DaYu-3DCloudRet across different cloud vertical structures, the test samples were grouped by CTH and cloud geometric thickness. Following the height thresholds of the International Satellite Cloud Climatology Project, CTH was divided into low (\textless3.2 km), middle (3.2--6.5 km), and high (\textgreater6.5 km) categories, and cloud thickness (CTH minus CBH) into 0--1, 1--2, 2--4, and \textgreater4 km intervals. CLP classification was evaluated using OA and the cloudy-region F1-score, and CER retrieval using MAE and RMSE (Fig.~\ref{fig:4}). Across the three CTH categories, the cloudy-region F1-score of CLP remains nearly constant at approximately 0.76--0.77, indicating that in-cloud phase identification is largely insensitive to CTH (Fig.~\ref{fig:4}(a)). In contrast, OA decreases with increasing CTH, from approximately 0.95 for low clouds to 0.83 for high clouds. The CER error varies non-monotonically with CTH, peaking for middle clouds and reaching a minimum for high clouds (MAE of 22.4 \ensuremath{\mu}m and RMSE of 35.5 \ensuremath{\mu}m), with low clouds in between (Fig.~\ref{fig:4}(b)).

With respect to cloud thickness, the CLP F1-score increases from approximately 0.59 for the 0--1 km group to 0.78 for the \textgreater4 km group, indicating improved phase identification in thicker clouds, whereas OA decreases from approximately 0.93 to 0.82 (Fig.~\ref{fig:4}(c)). The CER error is largest for the \textgreater4 km group (MAE and RMSE of approximately 24.4 and 37.8 \ensuremath{\mu}m) and smaller for the 0--1 and 2--4 km groups (Fig.~\ref{fig:4}(d)). These contrasts likely reflect differences in radiative sensitivity and vertical complexity. Thin clouds produce weak radiative signals that are readily masked by the clear-sky background, lowering the F1-score, whereas thick clouds yield stronger signals alongside greater internal microphysical complexity, improving phase identification while increasing CER error. In addition, the decrease in OA with increasing CTH and cloud thickness primarily stems from the reduced proportion of clear-sky grid cells, which exhibit the highest classification accuracy.

\subsection{Ablation experiments and feature importance}\label{sec:ablation}

\begin{table*}[!tb]
\caption{Retrieval performance of DaYu-3DCloudRet for CLP, CER, CTH, and CBH across different conditional input configurations.}
\label{tab:2}
\centering
\small
\renewcommand{\arraystretch}{1.3}
\begin{tabular*}{\textwidth}{@{\extracolsep{\fill}}lcccccccc@{}}
\hline
\multirow{2}{*}{\textbf{Configuration}} & \multicolumn{2}{c}{\textbf{CER (\ensuremath{\mu}m)}} & \multicolumn{2}{c}{\textbf{CLP}} & \multicolumn{2}{c}{\textbf{CTH (km)}} & \multicolumn{2}{c}{\textbf{CBH (km)}} \\
\cline{2-9}
& MAE & RMSE & OA & F1-score & MAE & RMSE & MAE & RMSE \\
\hline
AGRI + AHI + ERA5 & 23.06 & 36.25 & 0.87 & 0.78 & 1.12 & 1.94 & 1.32 & 2.40 \\
w/o AGRI & 23.05 & 35.88 & 0.87 & 0.77 & 1.26 & 2.16 & 1.39 & 2.50 \\
w/o AHI & 25.63 & 40.17 & 0.82 & 0.72 & 1.84 & 2.87 & 1.76 & 2.86 \\
w/o ERA5 & 23.98 & 37.43 & 0.84 & 0.73 & 1.78 & 2.88 & 1.62 & 2.68 \\
VIS + ERA5 & 23.67 & 37.07 & 0.85 & 0.74 & 1.51 & 2.46 & 1.52 & 2.64 \\
IR + ERA5 & 26.07 & 40.36 & 0.84 & 0.72 & 1.47 & 2.43 & 1.82 & 3.06 \\
\hline
\end{tabular*}
\end{table*}

To quantify the contribution of each input source, ablation experiments were performed for DaYu-3DCloudRet using the six configurations defined in Section~\ref{sec:evaluation}. Table~\ref{tab:2} summarizes the evaluation metrics for CLP, CER, CTH, and CBH, with CTH and CBH included because the parallax between the two geostationary views primarily constrains cloud vertical geometry.

The full-input DaYu-3DCloudRet (AGRI + AHI + ERA5) achieves the highest F1-score and the lowest CTH and CBH errors, with CTH and CBH MAEs of 1.12 and 1.32 km, respectively. Removing AHI degrades every metric substantially, raising the CER MAE to 25.63 \ensuremath{\mu}m and the CTH MAE to 1.84 km. Removing AGRI has a smaller and more selective effect: the CTH MAE increases to 1.26 km (and CBH MAE to 1.39 km), whereas the CER RMSE decreases marginally from 36.25 to 35.88 \ensuremath{\mu}m. The benefit of the second view is therefore concentrated in cloud vertical geometry.

ERA5 contributes mainly to cloud vertical localization and phase discrimination: without it, the CTH RMSE increases from 1.94 to 2.88 km and the CLP OA falls from 0.87 to 0.84. Restricting the input to a single spectral group shows that VIS + ERA5 outperforms IR + ERA5 for both CER (MAE of 23.67 versus 26.07 \ensuremath{\mu}m) and CBH (1.52 versus 1.82 km), while yielding comparable CTH accuracy (MAE of 1.51 versus 1.47 km). Shortwave-infrared reflectance responds directly to CER through size-dependent particle absorption, whereas thermal-infrared brightness temperatures lose microphysical sensitivity once clouds become optically thick.

\begin{figure*}[!tb]
\centering
\includegraphics[width=1\textwidth]{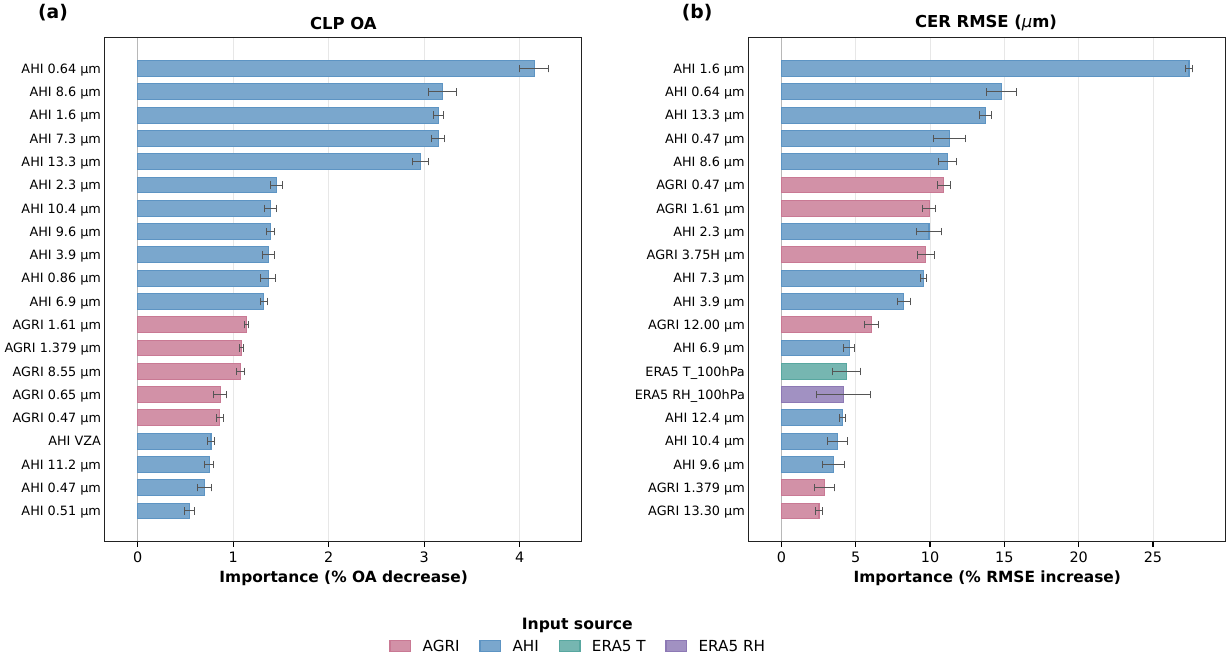}
\caption{Permutation feature importance of the top 20 input variables for (a) CLP classification and (b) CER retrieval. Bars show mean importance scores over five permutations, with error bars indicating $\pm$1 standard deviation.}
\label{fig:5}
\end{figure*}

Although the ablation experiments quantify the contribution of each input source, they do not resolve the roles of individual spectral channels and meteorological variables. Permutation feature importance~\cite{fisher2019} was therefore applied to both retrieval tasks of DaYu-3DCloudRet (Fig.~\ref{fig:5}). For each input feature, the entire channel maps were randomly permuted across test samples while preserving their internal spatial structure and keeping all other input features unchanged. Feature importance was quantified as the relative decrease in OA for CLP classification and the relative increase in RMSE for CER retrieval compared with the unpermuted baseline. For CLP (Fig.~\ref{fig:5}(a)), the five highest-ranked predictors are the AHI 0.64, 8.6, 1.6, 7.3, and 13.3 \ensuremath{\mu}m channels, which stand well above the remaining variables. Because OA is dominated by the clear-sky class, the leading role of the 0.64 \ensuremath{\mu}m visible channel reflects its function in cloud detection: reflectance at this wavelength is governed by optical thickness and separates cloudy from clear scenes before phase assignment. The other four channels provide complementary phase and altitude constraints: ice absorbs more strongly than liquid water at 1.6 \ensuremath{\mu}m, producing a marked reflectance contrast between the two phases; the 8.6 \ensuremath{\mu}m channel responds to the corresponding difference in emissivity; and the 7.3 \ensuremath{\mu}m water-vapor and 13.3 \ensuremath{\mu}m CO\textsubscript{2} absorption channels constrain mid-to-upper tropospheric moisture, CTH, and cloud-top temperature, which further condition the phase assigned at a given level. Notably, AHI channels generally outrank their AGRI counterparts, consistent with the ablation results in Table~\ref{tab:2}.

\begingroup
\setlength{\baselineskip}{12pt plus 0.8pt}
For CER (Fig.~\ref{fig:5}(b)), the ranking is dominated by the AHI 1.6 \ensuremath{\mu}m channel (increasing RMSE by approximately 27\%), followed by visible and thermal-infrared channels (AHI 0.64, 13.3, 0.47, and 8.6 \ensuremath{\mu}m, and AGRI 0.47 \ensuremath{\mu}m), with additional shortwave-infrared channels (AGRI 1.61 \ensuremath{\mu}m, AHI 2.3 \ensuremath{\mu}m, AGRI 3.75H \ensuremath{\mu}m, and AHI 3.9 \ensuremath{\mu}m) also making substantial contributions. Absorption by cloud particles in the shortwave-infrared bands increases with CER, making their reflectance directly sensitive to particle size, while the visible and thermal-infrared channels constrain cloud optical thickness, phase, and CTH, which jointly condition the vertical CER profile. Individual ERA5 variables rank far below the leading spectral channels (with only temperature and relative humidity at 100 hPa appearing among the top 20 predictors for CER), yet withholding ERA5 entirely degrades both CLP and cloud-height accuracy (Table~\ref{tab:2}). This likely reflects strong correlations between adjacent pressure levels: permuting a single level leaves redundant information in neighboring levels, causing single-variable permutation importance to understate the contribution of the full profile.

Overall, the feature-importance rankings of DaYu-3DCloudRet are physically consistent: visible channels establish cloud presence and optical thickness, shortwave-infrared channels constrain particle size and phase, thermal-infrared and water-vapor channels inform cloud-top temperature, emissivity, and vertical position, and ERA5 supplies the thermodynamic background.

\par\endgroup

\subsection{Case study}\label{sec:case-study}

\begin{figure*}[!tb]
\centering
\includegraphics[width=0.85\textwidth]{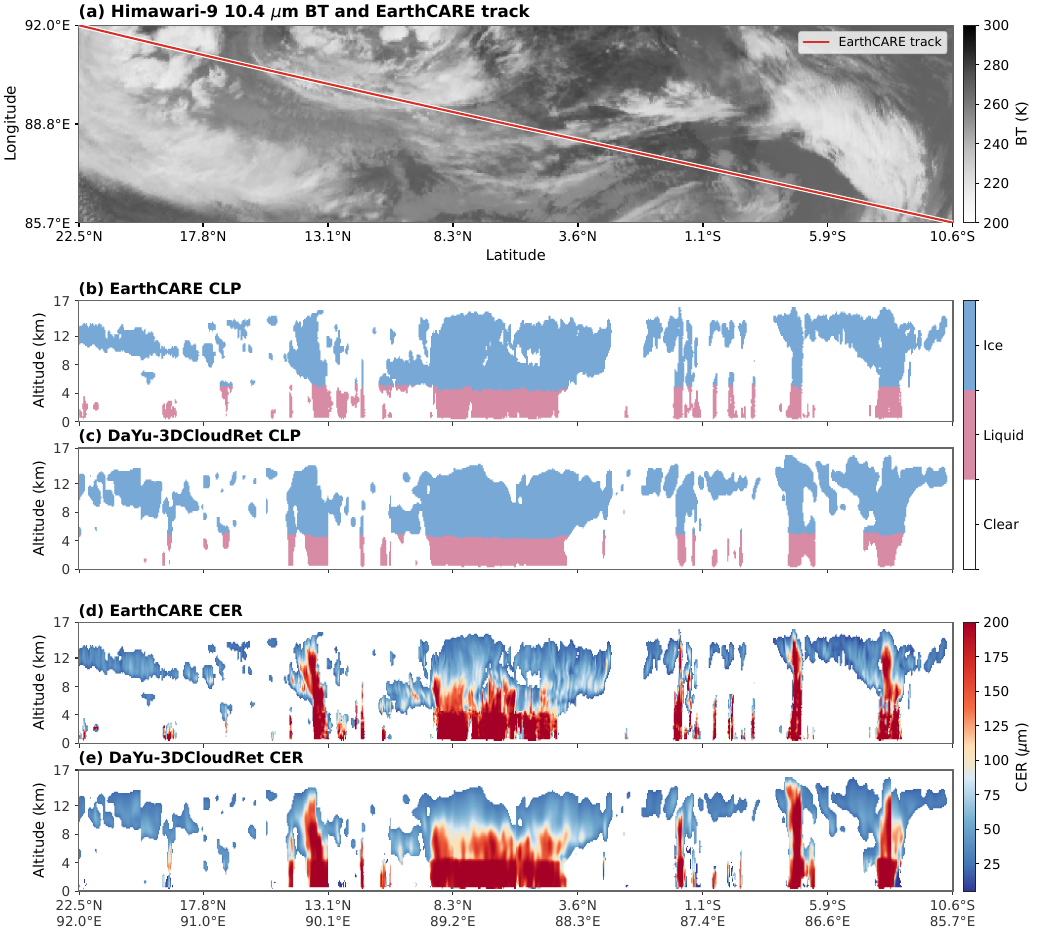}
\caption{Comparison of EarthCARE and DaYu-3DCloudRet cloud properties along the EarthCARE track on 11 April 2025 (08:01:01--08:09:33 UTC). (a) Himawari-9 10.4 \ensuremath{\mu}m brightness temperature (BT) and EarthCARE ground track. (b) EarthCARE CLP. (c) DaYu-3DCloudRet CLP. (d) EarthCARE CER. (e) DaYu-3DCloudRet CER.}
\label{fig:6}
\end{figure*}

To examine how DaYu-3DCloudRet reproduces cloud vertical structure under convectively active conditions, an EarthCARE overpass on 11 April 2025 (08:01:01--08:09:33 UTC) was selected (Fig.~\ref{fig:6}(a)). The track extends from 22.5\ensuremath{^{\circ}}N, 92.0\ensuremath{^{\circ}}E to 10.6\ensuremath{^{\circ}}S, 85.7\ensuremath{^{\circ}}E and samples diverse cloud regimes, including scattered cirrus, deep convection with extensive anvils, and isolated convective towers. The reference cross-section (Fig.~\ref{fig:6}(b)) shows ice clouds throughout most of the upper troposphere, with tops reaching 14--16 km, and liquid clouds confined below approximately 5 km. The DaYu-3DCloudRet retrieval (Fig.~\ref{fig:6}(c)) captures this ice-over-liquid stratification, the horizontal extent of the anvil, and the positions of the main cloud boundaries, although thin and fragmented clouds are less well resolved than optically thicker regions. For CER, the reference field (Fig.~\ref{fig:6}(d)) exhibits small particles in the upper-level ice clouds and larger particles at middle and lower levels, with narrow columns of elevated CER extending upward through the convective cores. The retrieval (Fig.~\ref{fig:6}(e)) reproduces this vertical transition and the locations of the large-particle regions, although it is smoother, with weaker and broader maxima.

Two factors contribute to this smoothing. Radiatively, once cloud optical thickness becomes large, upwelling radiance is dominated by the uppermost cloud layers, and multiple scattering reduces the sensitivity of visible, shortwave-infrared, and thermal-infrared observations to microphysical variations deeper within the cloud. Statistically, rare structures and localized CER extremes are underrepresented in the training data, limiting their reconstruction.

\begin{figure*}[!tb]
\centering
\includegraphics[width=0.94\textwidth]{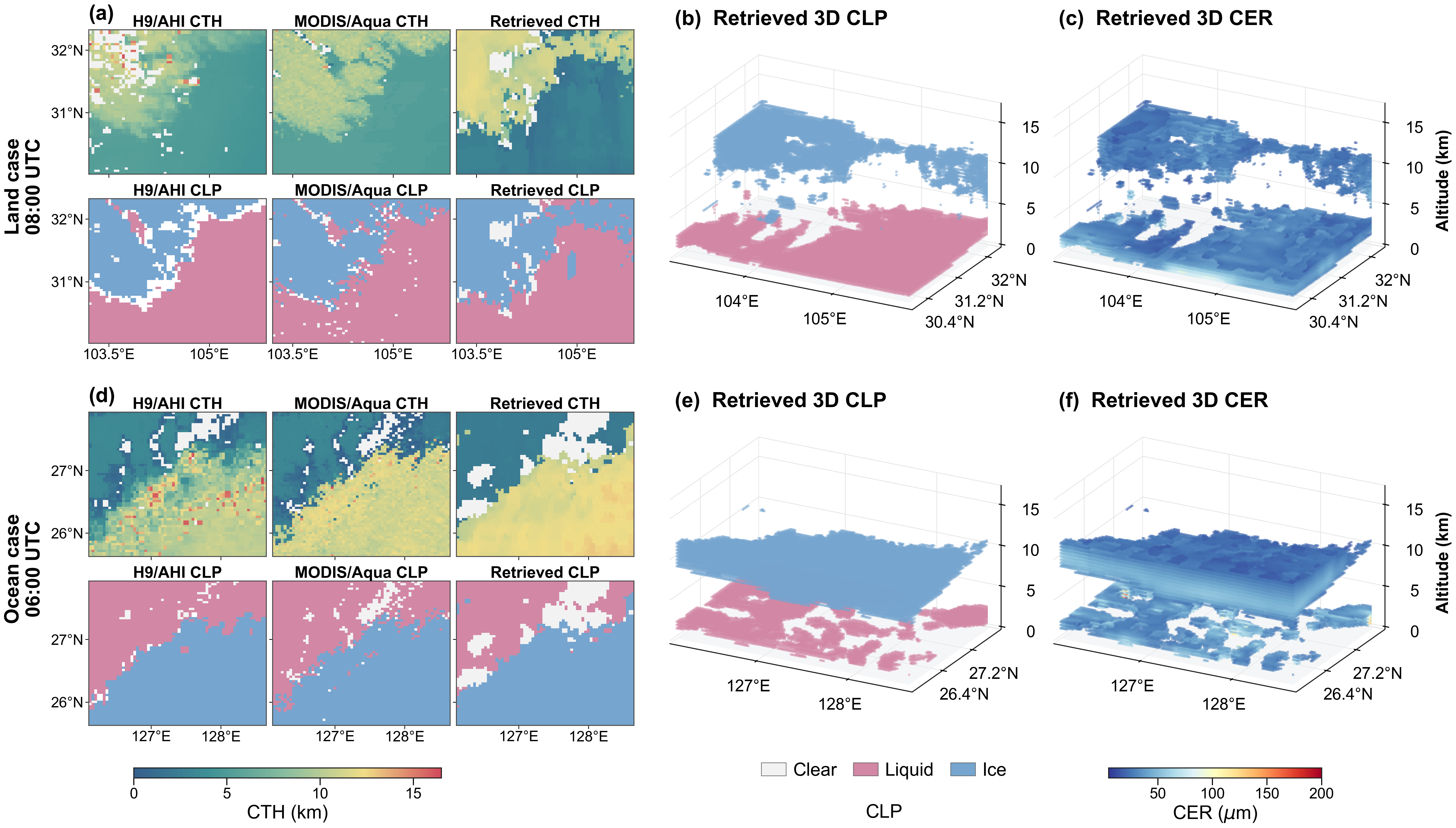}
\caption{3D cloud properties retrieved by DaYu-3DCloudRet for the (a--c) land (08:00 UTC) and (d--f) ocean (06:00 UTC) cases on 22 December 2025. (a, d) CTH and cloud-top CLP from Himawari-9, Aqua MODIS, and DaYu-3DCloudRet. (b, e) DaYu-3DCloudRet 3D CLP and (c, f) 3D CER distributions.}
\label{fig:7}
\end{figure*}

To further demonstrate its capability to reconstruct 3D cloud fields, DaYu-3DCloudRet was applied to land (08:00 UTC) and ocean (06:00 UTC) cloud cases on 22 December 2025 (Fig.~\ref{fig:7}). The retrieved CTH and cloud-top CLP were compared with the corresponding Himawari-9 and Aqua Moderate Resolution Imaging Spectroradiometer (MODIS) cloud products. In both cases, the three datasets show broadly consistent positions of the main cloud systems and large-scale spatial patterns of CTH and CLP (Fig.~\ref{fig:7}(a), (d)). Differences occur mainly in fragmented cloud regions and near cloud boundaries, where the DaYu-3DCloudRet fields are spatially smoother.

In the land case, the retrieved 3D fields reveal a distinct two-layer structure of low-level liquid clouds beneath upper-level ice clouds, with cloud tops reaching approximately 10--12 km (Fig.~\ref{fig:7}(b), (c)). Larger CER values occur mainly in the lower liquid layer, whereas small to moderate values dominate the upper ice layer. In the ocean case, the cloud field is more horizontally homogeneous and clearly stratified (Fig.~\ref{fig:7}(e), (f)), with an extensive upper-level ice cloud layer (tops near 10--11 km) overlying patchy low-level liquid clouds. CER values are predominantly small to moderate in the upper ice layer (increasing slightly toward its base), with locally larger values in the lower liquid layer. Overall, these cases demonstrate that DaYu-3DCloudRet effectively reconstructs 3D cloud fields and captures multilayer vertical structures unavailable from conventional 2D products.

\section{Conclusion and discussion}\label{sec:conclusion}

This study presents DaYu-3DCloudRet, a conditional diffusion model for retrieving 3D cloud properties from dual-geostationary satellite observations. It combines FY-4B AGRI and Himawari-8/9 AHI observations with ERA5 temperature and relative humidity profiles to estimate the 3D distributions of CLP and CER. Compared with narrow-swath EarthCARE observations, the model generates regional 3D cloud fields at the observation cadence of geostationary satellites, providing a basis for monitoring the rapid evolution of mesoscale cloud systems and complex weather events.

Quantitative evaluation against independent EarthCARE profiles showed that DaYu-3DCloudRet achieved a CLP classification OA of 87.35\% (F1-score of 0.78), with class-specific accuracies of 90.21\%, 73.70\%, and 79.05\% for clear sky, liquid cloud, and ice cloud, respectively. The MAE of CER retrieval was 23.06 \ensuremath{\mu}m (RMSE of 36.25 \ensuremath{\mu}m). The retrieved fields extended from 0 to 16 km in altitude, with horizontal and vertical grid spacings of 4 km and 200 m, respectively. Across the test set, the model maintained stable cloudy-region CLP performance across different CTHs and achieved higher phase-identification accuracy in thicker clouds. In the case studies, the retrievals reproduced the main vertical cloud structures, including upper-level ice clouds, lower-level liquid clouds, and a broad transition from smaller CER aloft to larger CER at middle and lower levels.

Ablation experiments further clarified the contributions of each input source and the underlying physical mechanisms. AHI provided the dominant spectral information for both retrieval tasks. Adding AGRI improved CTH and CBH estimates (reducing MAEs to 1.12 and 1.32 km, respectively), suggesting that the complementary observations from AGRI provide additional constraints on cloud vertical geometry, potentially associated with differences in satellite viewing geometry. By contrast, AGRI played a smaller role in CER retrieval, indicating that its contribution was stronger for cloud vertical localization than for particle-size characterization. ERA5 mainly supplied thermodynamic vertical structure that could not be independently retrieved from satellite radiances. Permutation feature importance analysis supported these findings: shortwave-infrared channels dominated CER retrieval, with visible and thermal-infrared channels also making substantial contributions, whereas visible, shortwave-infrared, water-vapor, and thermal-infrared channels jointly governed CLP classification. Together, these results highlight the complementary roles of multispectral observations, viewing geometry, and atmospheric profiles.

Several limitations remain. First, passive radiances have limited sensitivity to microphysical variability within optically thick clouds, which may contribute to the underestimation of localized CER maxima in some convective cores. In addition, the underrepresentation of rare extremes in the training data hinders DaYu-3DCloudRet from reconstructing sharp gradients and localized high values, leading to overly smooth retrievals. Second, the predominance of clear-sky grid cells in the training dataset may favor clear-sky classification in thin-cloud and cloud-edge regions. Classification errors in these regions may also reflect limitations of the CPR-based reference labels: optically thin cirrus clouds and tenuous upper portions of liquid clouds may fall below the radar detection threshold and thus be absent from the reference cloud mask.

Future work could incorporate EarthCARE Atmospheric Lidar observations and synergistic radar--lidar products to improve the representation of optically thin cirrus and tenuous cloud layers in the reference data, thereby reducing missed detections. Furthermore, radiative-transfer and vertical-continuity constraints, together with extreme-value-weighted loss functions, could be explored to better reconstruct localized CER extremes and sharp vertical gradients in deep convective clouds.

More broadly, the DaYu-3DCloudRet framework may be applicable to other regions with overlapping observations from two or more geostationary satellites, where complementary viewing geometries could offer additional constraints on cloud position and vertical structure. As weather and climate models move toward finer spatiotemporal resolutions and more explicit representations of cloud processes, vertically resolved and frequently updated cloud retrievals could become increasingly useful for model evaluation, supporting comparisons of modeled and retrieved cloud vertical structures and phase distributions, as well as assessments of cloud parameterization schemes. Overall, DaYu-3DCloudRet extends the use of geostationary satellite observations to 3D cloud-property retrieval and provides a basis for further investigations of cloud structure, evolution, and associated radiative effects.

\section*{Acknowledgement}

We sincerely appreciate the CFFF platform of Fudan University for providing the computational resources that facilitated this research.

% IEEE-style bibliography revised from the original 36 entries.
% All citation keys and their first-citation order are preserved.

% \newpage % Start biographies in the next column.
% \raggedbottom
% \input{biographies.tex}
% \vfill % Absorb remaining vertical space below the biographies.

\end{document}